\documentclass[runningheads]{llncs}

\usepackage[T1]{fontenc}
\usepackage{newtxtext}       % 
\usepackage[varvw]{newtxmath}     
\usepackage{tikz}
\usetikzlibrary{arrows.meta,positioning,calc,decorations.pathreplacing}
\usepackage[hidelinks]{hyperref}
\usepackage{graphicx}
\usepackage{array}
\usepackage{multirow}
\usepackage{amsmath}
\usepackage{mathtools}
\usepackage{booktabs}
\usepackage{tikz}
\usepackage{tcolorbox}
\usetikzlibrary{arrows.meta,calc}

\newcommand{\OPT}{\operatorname{OPT}}

\newcommand{\CycAP}{\textsc{CycAP}}
\newcommand{\DGMDC}{\textsc{Discrete-G-Min-Disc-Code}}

\newcommand{\hide}[1]{}

\newif\iffullversion
\fullversiontrue
\usepackage[misc]{ifsym}
\begin{document}
\title{Geometric Discriminating and Identifying Codes Revisited: Unit Intervals Are in RP}

\author{Gautam Kumar Das\inst{1}\orcidID{0000-0001-7471-2885} \and
Siddhartha~Sarkar\inst{2}\orcidID{0009-0003-5554-6801}\protect\hyperlink{corresponding-author}{\Letter}}
\authorrunning{G.K. Das and S. Sarkar}
\institute{Indian Institute of Technology Guwahati, India \email{gkd@iitg.ac.in} \and
Indian Institute of Science, Bengaluru, India \email{siddharthas1@iisc.ac.in}}
\maketitle
\begingroup
\renewcommand{\thefootnote}{\Letter}
\makeatletter
\let\@footnotetext\H@@footnotetext
\footnotetext{\hypertarget{corresponding-author}{Corresponding author.}}
\makeatother
\endgroup
\begin{abstract}
Given a set $P$ of $n$ points and a family $\mathcal{S}$ of $m$ geometric
objects, \textsc{Discrete Geometric Minimum Discriminating Code} asks for a
minimum subfamily $\mathcal{S}^\ast\subseteq\mathcal{S}$ that covers every
point and assigns distinct subsets of $\mathcal{S}^\ast$ to distinct points.
For unit intervals, only a PTAS was known, and polynomial-time solvability was
open (Dey, Foucaud, Nandy and Sen, Algorithmica~2023). The problem generalizes
\textsc{Minimum Identifying Code} on unit interval graphs, whose complexity has been open since Foucaud's PhD thesis (2012).

We settle both questions up to derandomization. We give a randomized exact
algorithm with one-sided error, based on polynomial identity testing. On every feasible instance, it always returns a feasible solution and returns an optimal one with probability at
least $1-\delta$, in time polynomial in the input size and $\log(1/\delta)$.
Hence both decision problems lie in $\mathsf{RP}$ and are not $\mathsf{NP}$-hard
unless $\mathsf{NP}=\mathsf{RP}$. The result extends to the continuous
unit-interval version.

For arbitrary intervals, we show that the problem is equivalent to
\textsc{Cycle Augmentation}, with feasible solutions and their costs preserved
exactly in both directions. This connects discriminating codes to connectivity
augmentation and yields $\mathsf{APX}$-hardness and a $1.29$-approximation in the unweighted setting,
improving the previous factor~$2$. In the weighted setting, it yields a
$(1.5+\varepsilon)$-approximation.

For axis-parallel unit squares, we give an LP-relative $3$-approximation for
hitting unit-height rectangles stabbed by a horizontal line with points from a
given set, a problem of independent interest. It yields a polynomial-time
algorithm returning a discriminating code of size at most
$48\cdot\mathrm{OPT}+1$, improving the previously known best bound of
$64\cdot\mathrm{OPT}+1$. We also prove $\mathsf{APX}$-hardness.

\end{abstract}

\section{Introduction}\label{sec:intro}

An \emph{identification problem} asks for a small collection of tests whose pattern of outcomes uniquely identifies any item from a known set of candidates. Such problems arise in fault testing and biological identification~\cite{MoretS85}, fault diagnosis in multiprocessor systems~\cite{KarpovskyCL98}, and location detection with sensor networks~\cite{RaySTU04,LaifenfeldTCS09,BasuDNS19}. 
This paper studies the geometric version of the problem in which the objects are points and the tests are intervals or axis-parallel unit squares.

\paragraph{Identification in set systems and graphs.}
We recall three classical formulations. Throughout, $N(v)$ and $N[v]$ denote the open and closed neighbourhood of a vertex~$v$.

In \textsc{Test Cover}, the input consists of a finite ground set $V$ and a family $\mathcal T\subseteq 2^V$ of tests~\cite{GareyJ79,MoretS85}.
The goal is to find a minimum-size subfamily $\mathcal C\subseteq\mathcal T$ that
\emph{separates} every pair of distinct $u,v\in V$, i.e., some test $T\in\mathcal C$ contains exactly one of $u$ and $v$.

In \textsc{Minimum Discriminating Code} (\textsc{Min-Disc-Code}), the input is a bipartite graph $B=(U\cup V,E)$. We seek a smallest $C\subseteq U$ for which the sets $N(v)\cap C$, $v\in V$, are nonempty and pairwise distinct~\cite{CharbitCCH06,CharonCHL08}.
In \textsc{Minimum Identifying Code} (\textsc{Min-ID-Code}), we seek a smallest $C\subseteq V(G)$ for which the closed-neighbourhood traces $N[v]\cap C$, $v\in V(G)$, are nonempty and pairwise distinct~\cite{KarpovskyCL98}.

\textsc{Min-Disc-Code} is \textsc{Test Cover} with the tests $\{N(u):u\in U\}$, plus the requirement that every element is covered. A separating family leaves at most one element uncovered, so the two optima differ
by at most one~\cite{GledelP19}. Likewise, \textsc{Min-ID-Code} on $G$ is exactly
\textsc{Min-Disc-Code} on the bipartite incidence graph between $V(G)$ and the
closed neighbourhoods of~$G$~\cite{CharbitCCH06,Foucaud15}. A feasible solution exists if and only if every element lies in some test and no two elements belong to exactly the same tests, which is checkable in polynomial time. We also mention \textsc{Locating-Dominating Set}, in which only
vertices outside $C$ must be distinguished~\cite{Slater88}.

These problems are NP-hard in
general~\cite{GareyJ79,CharonHL03,CharbitCCH06,CharonCHL08}. They can be approximated within
a logarithmic factor, and sub-logarithmic ratios are ruled out under standard assumptions~\cite{GravierKM08,LaifenfeldT08,Suomela07,Foucaud15}.
For \textsc{Test Cover}, see~\cite{HalldorssonHR01,DeBontridderEtAl03}.
\textsc{Min-ID-Code} remains log-APX-hard on bipartite, split and co-bipartite
graphs~\cite{Foucaud15} and on bipartite graphs of girth at least six~\cite{BousquetLLPT15}.
It is NP-complete on interval and permutation graphs, even of diameter two~\cite{FoucaudMNPV17b}, and on unit disk graphs~\cite{MullerS09}. On the
positive side, it admits a $6$-approximation on interval graphs~\cite{BousquetLLPT15} and is solvable in linear time on graphs of bounded
clique-width~\cite{CourcelleMR00}.

\textsc{Min-ID-Code} is fixed-parameter tractable in the solution size $k$~\cite{FoucaudMNPV17b}. A unit interval graph with an identifying code of size $k$ has $O(k)$ vertices~\cite{FoucaudMNPV17a}. For kernelization of \textsc{Test Cover}, see~\cite{GutinMY13}. Tight double-exponential bounds apply to \textsc{Locating-Dominating Set} in the treewidth of its input graph and to \textsc{Test Cover} in the treewidth of its auxiliary graph~\cite{ChakrabortyFMT24,FoucaudGKLMST24}.

\paragraph{Geometric discriminating codes.}
In the \emph{discrete} geometric problem we are given a set $P$ of points and
a set $\mathcal S$ of objects in $\mathbb R^d$
(\textsc{Discrete-\allowbreak G-\allowbreak Min-\allowbreak Disc-\allowbreak Code}). We seek a minimum-size $\mathcal S^*\subseteq\mathcal S$ such
that every point lies in some member of $\mathcal S^*$ and no two points lie in
exactly the same objects. This is \textsc{Min-Disc-Code} on the point--object incidence graph ($U=\mathcal S$, $V=P$). 
In the \emph{continuous} version
\textsc{Continuous-\allowbreak G-\allowbreak Min-\allowbreak Disc-\allowbreak Code}, only $P$ is given and the objects may be selected from a prescribed,  potentially infinite class. The discrete problem was introduced in the context of structural health monitoring, with an ILP formulation by Basu et al.~\cite{BasuDNS19}. The continuous problem was introduced under a different name by Gledel and Parreau~\cite{GledelP19}, who proved it NP-complete for disks of fixed radius. A systematic study of both versions is due to Dey, Foucaud, Nandy, and Sen~\cite{DeyFNS20,DeyFoucaudNandySen2023}.

In one dimension, the objects are intervals, and \emph{unit} intervals are closed intervals of length exactly one. For arbitrary intervals, the continuous
problem is polynomial-time solvable~\cite{GledelP19}. The discrete problem is NP-complete and admits a $2$-approximation~\cite{DeyFoucaudNandySen2023}. For unit intervals,
both versions admit a PTAS~\cite{DeyFoucaudNandySen2023}, but their complexity is open~\cite{DeyFoucaudNandySen2023}.
Gledel and Parreau studied the continuous version for collinear points and disks of a fixed radius~$r$ and gave a linear-time algorithm~\cite{GledelP19}. Such disks realize every block of consecutive points spanning at most~$2r$, that is, intervals of length
\emph{at most} $2r$. In this paper, every interval has length exactly one. The discrete version restricts the choice to a given finite family of such intervals, whereas the continuous version allows every translate of $[0,1]$.

Given a family $\mathcal{I}$ of \emph{identifiable} unit intervals on the real line, the \textsc{Minimum Identifying Code} problem asks for a minimum-cardinality
subfamily $\mathcal{C}\subseteq\mathcal{I}$ such that, for every $I\in\mathcal{I}$, the set
$\{C\in\mathcal{C} : C\cap I\neq\emptyset\}$
is nonempty, and these sets are distinct for every two distinct intervals $I,J\in\mathcal{I}$ \cite{Foucaud12thesis}.
Consequently, the unit-interval case of \textsc{Discrete-\allowbreak G-\allowbreak Min-\allowbreak Disc-\allowbreak Code} generalizes \textsc{Min-ID-Code} on unit interval graphs; this connection was already noted in~\cite{GledelP19,DeyFoucaudNandySen2023}. Despite extensive study, the complexity of \textsc{Min-ID-Code} on
\emph{unit} interval graphs has remained
open~\cite{FoucaudMNPV17b,GledelP19,DeyFoucaudNandySen2023}. Only a PTAS is known~\cite{Foucaud12thesis}.

In two dimensions, with axis-parallel unit squares, both versions are NP-complete. In the journal version~\cite{DeyFoucaudNandySen2023}, Dey et al.\
revised the bounds stated in the conference version~\cite{DeyFNS20}.
Their polynomial-time algorithms return solutions of size at most
$16\cdot\mathrm{OPT}+1$ in the continuous case and
$64\cdot\mathrm{OPT}+1$ in the discrete case. The same bound holds for \textsc{Min-ID-Code} on unit square graphs given an appropriate geometric model~\cite{DeyFoucaudNandySen2023}.

\subsection{Our contributions}
Table~\ref{tab:results} summarises our results next to the previous state of
the art. Here $n=|P|$.

\begin{enumerate}
\item \textbf{\textsc{Discrete-\allowbreak G-\allowbreak Min-\allowbreak Disc-\allowbreak
Code} with unit intervals is in
$\mathrm{RP}$.}
We give a randomized polynomial-time algorithm for
\textsc{Discrete-\allowbreak G-\allowbreak Min-\allowbreak Disc-\allowbreak
Code} with unit intervals
(Section~\ref{sec:unit-interval-randomized}). The algorithm correctly reports infeasible instances. On every feasible instance, it returns a discriminating code and returns an optimum solution with probability at least $1-\delta$, in time polynomial in the input size and $\log(1/\delta)$. Consequently, the decision version lies in $\mathrm{RP}$. This resolves the open question of~\cite{DeyFoucaudNandySen2023} up to derandomization. The randomized algorithm also extends to the continuous unit-interval version of \textsc{G-Min-Disc-Code}.
\item \textbf{\textsc{Min-ID-Code} on unit interval graphs is in $\mathrm{RP}$.} Our randomized algorithm extends to \textsc{Min-ID-Code} on unit interval
graphs (Section~\ref{sec:min-id-code}). Given only the graph, a unit interval model can be constructed in polynomial time~\cite{Roberts69,Gardi07}, and graphs containing \emph{true twins} (distinct vertices $u,v$ with $N[u]=N[v]$) are correctly reported
as infeasible. For every unit interval graph without true twins and every $\delta>0$, the algorithm always returns an identifying code and returns a minimum one
with probability at least $1-\delta$, in time polynomial in the input size and
$\log(1/\delta)$. Consequently, the decision version of
\textsc{Min-ID-Code} on unit interval graphs belongs to $\mathrm{RP}$, settling its longstanding complexity question up to derandomization.

\item \textbf{Arbitrary intervals: An exact equivalence with cycle augmentation.}
  We show that \textsc{Discrete-\allowbreak G-\allowbreak Min-\allowbreak Disc-\allowbreak Code} with arbitrary intervals is
  equivalent, in both directions and preserving solution size, to the Cycle
  Augmentation Problem (CycAP) of Gálvez et al.~\cite{GalvezGJS21}. The
  equivalence also holds with weights (Section~\ref{sec:interval-cycap}).
  Consequently the interval problem is APX-hard via~\cite{GalvezGJS21}, which
  strengthens the NP-hardness of~\cite{DeyFoucaudNandySen2023}.
  It admits a $1.29$-approximation via~\cite{CecchettoTraubZenklusen2024}, improving the factor~$2$
  of~\cite{DeyFoucaudNandySen2023}.
  For weighted intervals, the equivalence yields a
  $(1.5+\varepsilon)$-approximation via~\cite{TraubZ23}, since weighted CycAP is a special case of weighted connectivity augmentation. 

\item \textbf{Unit squares.} We show that the discrete problem with axis-parallel
  unit squares is APX-hard (Section~\ref{sec:unit-squares}). We also improve the
  upper bound $64\cdot\mathrm{OPT}+1$ of~\cite{DeyFoucaudNandySen2023} to $48\cdot\mathrm{OPT}+1$,
  via a factor-$3$ LP-relative rounding for hitting rectangles stabbed by a
  horizontal line. This replaces the factor~$4$ used
  in~\cite[Lemma~22]{DeyFoucaudNandySen2023}.
\end{enumerate}

\begin{table}[htbp]
\centering
\caption{Summary of results. ``Open'': neither hardness nor an exact
polynomial-time algorithm was known. ``RP'': the decision version is in RP, via
a randomized exact algorithm. The
unit-interval results cover the discrete and continuous versions.
$^{\dagger}$\textsc{Min-ID-Code} on unit interval graphs.}\label{tab:results}
\footnotesize
\renewcommand{\arraystretch}{1.15}\setlength{\tabcolsep}{4pt}
\begin{tabular}{|l|l|l|}
\hline
\textbf{Setting} & \textbf{Previously known} & \textbf{This paper}\\
\hline
Intervals & NP-hard; $2$-apx.~\cite{DeyFoucaudNandySen2023}
  & APX-hard; $\equiv$ CycAP; $1.29$-apx.[Cor \ref{cor:interval-approx}]\\
Weighted intervals & -- & $\equiv$ weighted CycAP;
  $(1.5{+}\varepsilon)$ [Cor \ref{cor:interval-approx}]\\
Unit intervals & open; PTAS~\cite{DeyFoucaudNandySen2023}
  & RP [Thm \ref{thm:unit-interval-randomized}]\\
ID codes$^{\dagger}$ & open; PTAS~\cite{Foucaud12thesis}
  & RP [Cor \ref{cor:min-id-unit-interval-rp}]\\
Unit squares & NP-hard; $64\,\mathrm{OPT}{+}1$~\cite{DeyFoucaudNandySen2023}
  & APX-hard [Thm \ref{thm:squares-hardness}]; $48\,\mathrm{OPT}{+}1$ [Cor \ref{cor:squares-48}]\\
\hline
\end{tabular}
\end{table}

\paragraph{Organization.}
Sections~\ref{sec:unit-interval-randomized} and~\ref{sec:min-id-code} treat unit intervals. Sections~\ref{sec:interval-cycap} and~\ref{sec:unit-squares} treat arbitrary intervals and unit squares, respectively.

\section{Unit-Interval Discriminating Codes are in RP}
\label{sec:unit-interval-randomized}

First, we consider \DGMDC{} when all input objects are unit intervals.
Unlike arbitrary intervals, unit intervals satisfy a strong locality property:
once every point is covered, it suffices to discriminate consecutive points~\cite[Observation~2]{DeyFoucaudNandySen2023}. We exploit this property to obtain a randomized polynomial-time algorithm.

Throughout this section, let the input point set be $P=\{p_1,\ldots,p_n\}$, where $p_1<\cdots<p_n$, and let $\mathcal S$ be the family of input unit intervals. We preprocess the input in two steps. First, we discard intervals containing no point of $P$. Second, among intervals containing exactly the same points of $P$, we keep just one. These steps preserve the optimum value.
Our main result is the following randomized polynomial-time algorithm for the unit-interval case.

\begin{theorem}
\label{thm:unit-interval-randomized}
For every $0<\delta<1$, there is a randomized polynomial-time algorithm for
\DGMDC{} with unit intervals that has the following properties.
If the instance is infeasible, the algorithm reports this correctly.
Otherwise, the algorithm always returns a feasible discriminating code and
returns an optimum discriminating code with probability at least $1-\delta$.
After the preprocessing described above, the algorithm uses $O(n^7)$ operations over a finite field of size polynomial in $n$ and $1/\delta$.
\end{theorem}

The proof proceeds in three steps. We first reformulate the unit-interval problem
as an ordered edge-selection problem. We then encode suitable edge selections
by a determinant over a field of characteristic two. Finally, we use
polynomial identity testing to recover the optimum value with one-sided error.

\subsection{The endpoint graph}

\begin{figure}[htbp]
\centering
\begin{tikzpicture}[x=0.85cm,y=0.85cm,
                    point/.style={circle,fill=black,inner sep=1.6pt},
                    gap/.style={font=\small},
                    every node/.style={font=\small}]

% Left panel
\node at (2.8,1.55) {\textbf{Unit-interval instance}};
\draw (-0.2,0) -- (5.8,0);

\node[point,label=below:$p_1$] at (0.5,0) {};
\node[point] at (1.5,0) {};
\node at (2.15,0) {$\cdots$};
\node[point,label=below:$p_{a+1}$] at (2.8,0) {};
\node[point] at (3.55,0) {};
\node at (4.05,0) {$\cdots$};
\node[point,label=below:$p_b$] at (4.8,0) {};
\node[point,label=below:$p_n$] at (5.55,0) {};

\draw[line width=1pt] (2.45,0.65) -- (5.15,0.65);
\draw (2.45,0.55) -- (2.45,0.75);
\draw (5.15,0.55) -- (5.15,0.75);
\node[above] at (3.8,0.65) {$I$};

\node[gap] at (2.15,-0.62) {$a$};
\node[gap] at (5.15,-0.62) {$b$};
\node at (3.8,-1.0) {endpoints of $I$ lie in gaps $a$ and $b$};

% Arrow
\draw[->,thick] (6.15,0.25) -- (7.15,0.25);

% Right panel
\node at (9.7,1.55) {\textbf{Endpoint graph}};
\foreach \x/\lab in {7.45/0,8.00/1,9.15/a,10.80/b,11.95/n}
  {
    \node[point] at (\x,0) {};
    \node[below] at (\x,-0.08) {$\lab$};
  }
\node at (8.58,0) {$\cdots$};
\node at (9.98,0) {$\cdots$};
\node at (11.38,0) {$\cdots$};

\draw[bend left=40,thick] (9.15,0) to node[above] {$e_I$} (10.80,0);

% \node at (5.6,-1.55) {(schematic; distances are not to scale)};
\end{tikzpicture}
\caption{An interval $I$ containing
$p_{a+1},\ldots,p_b$ is represented by the edge $\{a,b\}$ of the
endpoint graph.}
\label{fig:unit-interval-endpoint-graph}
\end{figure}
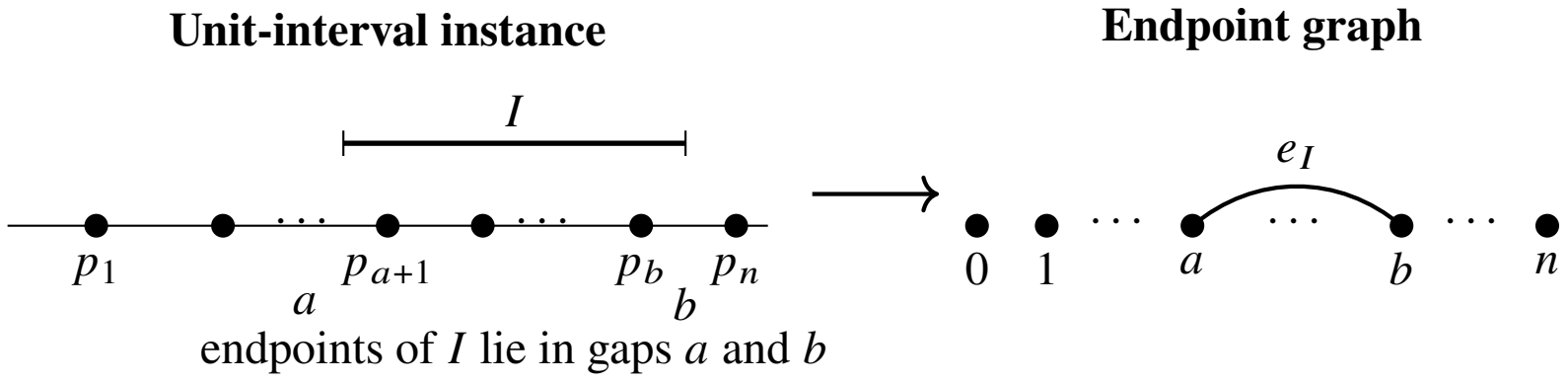

The points of $P$ determine $n+1$ gaps, which we index by
$0,\ldots,n$: gap $0$ lies to the left of $p_1$, gap $n$ lies to the
right of $p_n$, and gap $i$, for $1\le i<n$, lies between $p_i$ and
$p_{i+1}$.
Every nonempty interval $I\in\mathcal S$ contains a consecutive block of
points. Hence there are unique integers $0\le a(I)<b(I)\le n$ such that
$I$ contains precisely
$p_{a(I)+1},\ldots,p_{b(I)}$.
We associate $I$ with the edge
$e_I=\{a(I),b(I)\}$ of a graph $G$ on vertex set
$V=\{0,\ldots,n\}$. We call $G$ the \emph{endpoint graph}. Figure~\ref{fig:unit-interval-endpoint-graph} illustrates this construction.

For $X\subseteq V$, let $\delta(X)$ denote the edges of $G$ with exactly one endpoint in $X$. For $0\le k<n$, the \emph{prefix cut} at $k$ is $\delta(X_k)$, where $X_k=\{0,\ldots,k\}$.
The following two observations are immediate from the construction.
First, for $1\le i\le n$,
an interval $I$ contains $p_i$ if and only if $e_I$ crosses
the prefix cut $\delta(X_{i-1})$.
Second, for $1\le i<n$, an interval $I$ contains exactly one of
$p_i,p_{i+1}$ if and only if $e_I$ is incident with vertex $i$.
We obtain the following exact reformulation.

\begin{lemma}
\label{lem:unit-interval-endpoint-characterization}
Let $\mathcal D\subseteq\mathcal S$, and let
$F_{\mathcal D}:=\{e_I : I\in\mathcal D\}$.
Then $\mathcal D$ is a discriminating code for $P$ if and only if
\begin{enumerate}
    \item every vertex of $G$ is incident with at least one edge of
    $F_{\mathcal D}$; and
    \item $F_{\mathcal D}\cap\delta(X_k)\neq\emptyset$ for every
    $0\le k<n$.
\end{enumerate}
Moreover, $|\mathcal D|=|F_{\mathcal D}|$.
\end{lemma}
\begin{proof}
By construction, $p_i$ is covered by $\mathcal D$ if and only if
$F_{\mathcal D}\cap\delta(X_{i-1})\neq\emptyset$. Thus, Condition~2 is
equivalent to covering every point.
For $1\le i<n$, the pair $p_i,p_{i+1}$ is discriminated by $\mathcal D$ if
and only if vertex $i$ is incident with an edge of $F_{\mathcal D}$.
Moreover, incidence at vertices $0$ and $n$ is equivalent to covering
$p_1$ and $p_n$, respectively. Hence Conditions~1 and~2 are equivalent to
covering every point and discriminating every consecutive pair. By
\cite[Observation~2]{DeyFoucaudNandySen2023}, this is equivalent to
$\mathcal D$ being a discriminating code.
Finally, the map $I\mapsto e_I$ is injective because no two remaining intervals contain exactly the same points of \(P\). Therefore,
$|\mathcal D|=|F_{\mathcal D}|$. \qed
\end{proof}

\subsection{Matching-and-attachment representations}

We next introduce a representation of feasible edge sets of the endpoint graph $G$ that is amenable to algebraic encoding. We call an edge set $F\subseteq E(G)$ \emph{feasible} if it satisfies Conditions~1 and~2 of
Lemma~\ref{lem:unit-interval-endpoint-characterization}. 
The following lemma provides the forest structure needed for the matching-and-attachment representation.

\begin{lemma}
\label{lem:unit-interval-optimum-forest}
Every minimum-cardinality feasible edge set in $G$ is a forest.
\end{lemma}
\begin{proof}
Let $F$ be a minimum-cardinality feasible edge set. Suppose, for a contradiction, that $F$ contains all edges of some cycle $C$ in $G$. 
For any $e=uv\in E(C)$, let $F':=F\setminus\{e\}$. Both $u$ and $v$ remain
incident with edges of $C$. If $e\in\delta(X_k)$, then $u$ and $v$ lie on opposite sides of the cut, so the remaining $u$--$v$ path contains another edge of $\delta(X_k)$. Thus $F'$ is feasible, contradicting the minimality of $F$. \qed
\end{proof}

A \emph{representation} is a pair $(M,f)$, where $M$ is a matching of $G$ and,
for every vertex $v\notin V(M)$, $f(v)\in N_G(v)$. We call the choice of $f(v)$ the \emph{attachment choice} for $v$.
The represented edge set is
$F(M,f)
=
M\cup
\bigl\{\{v,f(v)\}:v\notin V(M)\bigr\}$.

Let $N:=|V(G)|=n+1$. Since $M$ covers $2|M|$ vertices, the representation consists of $|M|$
matching edges and $N-2|M|$ attachment choices. Counting one unit per matching edge and one per attachment choice gives the \emph{representation cost} $c(M,f)=|M|+(N-2|M|)=N-|M|$.
Notice that $F(M,f)$ covers every vertex. Since two attachment choices may refer to the same edge, we only have $|F(M,f)|\le c(M,f)$ in general. The next lemma shows that optimizing over representations preserves the optimum value.

\begin{lemma}
\label{lem:representation-optimum}
Assume that $G$ admits a feasible edge set, and let $\operatorname{OPT}$
denote the minimum size of such an edge set. Then
\[
\operatorname{OPT}
=
\min\bigl\{
c(M,f):
(M,f)\text{ is a representation and }
F(M,f)\text{ crosses every prefix cut}
\bigr\}.
\]
\end{lemma}

\begin{proof}
For any representation $(M,f)$ considered in the minimum, $F(M,f)$ covers every vertex and crosses every prefix cut, so it is feasible. Hence, $\operatorname{OPT}\le |F(M,f)|\le c(M,f)$.

Conversely, let $F^\star$ be an optimum feasible edge set. By
Lemma~\ref{lem:unit-interval-optimum-forest}, $F^\star$ is a forest.
Select one edge from each component and let $M$ be the set of selected edges; then $M$ is a matching. 
Root each component of $F^\star$ at its chosen edge. For every $v\notin V(M)$, let $f(v)$ be the neighbour of $v$ on the unique path to
this edge. Then the attachment edges are precisely the edges of $F^\star\setminus M$, and hence $F(M,f)=F^\star$. 
Since $F^\star$ is a forest on $N$ vertices with $r$ components, it has $N-r$ edges. Hence, $|M|=r$ and $|F^\star|=N-r$. Therefore,
$c(M,f)=N-|M|=N-r=|F^\star|=\operatorname{OPT}$, which proves the claim. \qed
\end{proof}

\subsection{Algebraic encoding}

Fix a finite field $\mathbb F_q$ of characteristic two.
For every edge $e\in E(G)$ introduce a distinct indicator variable $Y_e$, and for every ordered pair $(v,u)$ with
$\{u,v\}\in E(G)$ introduce a distinct indicator variable $Z_{v,u}$.
For integers $0\le i\le j\le n$, let
$U_{i,j}=\{i,\ldots,j\}$. Let $t$ be another variable, distinct from all indicator variables.
Define a symmetric matrix $A_{i,j}(t)$ indexed by $U_{i,j}$ as follows:
\[
(A_{i,j}(t))_{v,v}
=
t
\sum_{\substack{u\in U_{i,j}\\\{u,v\}\in E(G)}}
Z_{v,u}^{\,2},
\]
and, for $u\neq v$,
\[
(A_{i,j}(t))_{u,v}
=
\begin{cases}
Y_{\{u,v\}}, & \text{if }\{u,v\}\in E(G),\\
0, & \text{otherwise}.
\end{cases}
\]
Let $D_{i,j}(t)=\det A_{i,j}(t)$.
Lemma~\ref{lem:representation-determinant} shows that each monomial of $D_{i,j}(t)$ encodes a unique representation $(M,f)$ on the induced subgraph $G[U_{i,j}]$. Each matching edge $e\in M$ contributes a factor $Y_e^2$, and each unmatched vertex $v$ contributes a factor $tZ_{v,f(v)}^2$, where $f(v)$ is the
neighbour to which $v$ is attached. Thus the exponent of $t$ counts the unmatched vertices.

\begin{lemma}
\label{lem:representation-determinant}
For every $0\le i\le j\le n$,
\[
D_{i,j}(t)
=
\sum_{(M,f)}
t^{|U_{i,j}|-2|M|}
\left(
\prod_{e\in M}Y_e
\prod_{v\in U_{i,j}\setminus V(M)}
Z_{v,f(v)}
\right)^2,
\]
where the sum ranges over all pairs $(M,f)$ such that $M$ is a matching of
$G[U_{i,j}]$ and, for every
$v\in U_{i,j}\setminus V(M)$, the vertex $f(v)$ is a neighbour of $v$ in
$G[U_{i,j}]$. Moreover, distinct pairs $(M,f)$ contribute distinct
monomials.
\end{lemma}
\begin{proof}
Expand the determinant as a sum over all permutations $\pi$ of $U_{i,j}$. In characteristic two,
permutation signs may be ignored. If a permutation $\pi$ contains a cycle
of length at least three, then $\pi\neq\pi^{-1}$; moreover, symmetry of the
matrix implies that $\pi$ and $\pi^{-1}$ contribute the same product.
Their contributions, therefore, cancel.
After cancellation, only permutations consisting of fixed points and transpositions remain. For such a permutation to contribute a nonzero term, each transposition must exchange the endpoints of an edge of $G[U_{i,j}]$. These edges form a matching $M$ because the transpositions are disjoint, and each edge $e\in M$ contributes a factor $Y_e^2$. Each fixed point $v$ contributes a chosen diagonal term $tZ_{v,f(v)}^2$, corresponding to a neighbour $f(v)$. Since there are $|U_{i,j}|-2|M|$ fixed points, this gives the stated power of $t$. Conversely, every pair $(M,f)$ in the statement determines exactly such a permutation and choice of diagonal terms.

Finally, since all indicator variables are distinct, the $Y$-variables in a monomial uniquely determine $M$. Once $M$ is known, for each $v\in U_{i,j}\setminus V(M)$, the factor $Z_{v,u}^2$ uniquely determines $f(v)=u$. Hence, distinct pairs $(M,f)$ contribute distinct monomials. \qed
\end{proof}
If the monomial for $(M,f)$ has exponent $d$ in $t$, then
$d=|U_{i,j}|-2|M|$, so its representation cost is
$|U_{i,j}|-|M|=(|U_{i,j}|+d)/2$.

\subsection{Enforcing the prefix-cut constraints}

The determinant counts all representations, including those whose represented
edge sets leave some prefix cut empty. We remove them using a simple first-empty-cut decomposition.
The \emph{prefix cuts} of $U_{i,j}$ are the cuts $\{i,\ldots,k\}\mid\{k+1,\ldots,j\}$ for $i\le k<j$.
Let $Q_{i,j}(t)$ denote the sum of precisely those monomials in $D_{i,j}(t)$ whose represented edge set crosses every prefix cut of $U_{i,j}$. For a singleton block, we set $Q_{i,i}(t)=D_{i,i}(t)$.

\begin{lemma}
\label{lem:first-empty-prefix-recurrence}
For every $i<j$,
\[
Q_{i,j}(t)
=
D_{i,j}(t)
-
\sum_{k=i}^{j-1}
Q_{i,k}(t)D_{k+1,j}(t).
\]
\end{lemma}

\begin{proof}
Consider a representation counted by $D_{i,j}$ that does not cross every prefix cut of $U_{i,j}$, and let $k$ be the smallest index such that no represented edge crosses
$\{i,\ldots,k\}\mid\{k+1,\ldots,j\}$.
Since no represented edge crosses this cut, every matching edge and every attachment edge lies entirely on one side. Hence the representation splits
uniquely into a representation on $U_{i,k}$ and one on $U_{k+1,j}$.
By the minimality of $k$, the representation on $U_{i,k}$ crosses every prefix cut of that block. The representation on $U_{k+1,j}$ is unrestricted.
Conversely, every such pair has first empty cut $k$. Thus, the invalid monomials form the disjoint union of the classes counted by
$Q_{i,k}(t)D_{k+1,j}(t)$, over $i\leq k<j$. Subtracting them from $D_{i,j}(t)$ proves the recurrence. \qed
\end{proof}

\begin{corollary}
\label{cor:optimum-from-q}
Let $Q(t):=Q_{0,n}(t)$. Suppose the instance is feasible. Let $d^\star$ be the smallest nonnegative integer $d$ for which the coefficient of $t^d$ in $Q(t)$ is a nonzero polynomial in the indicator variables $Y$ and $Z$.
Then $\operatorname{OPT}=(N+d^\star)/2$.
\end{corollary}

\begin{proof}
By Lemma~\ref{lem:representation-determinant}, distinct representations
contribute distinct monomials. Thus the coefficient $[t^d]Q(t)$ of $t^d$ is nonzero exactly when some representation $(M,f)$ has $d$ unmatched vertices and $F(M,f)$ crosses every prefix cut. Such a representation has cost $(N+d)/2$. By the definition of $d^\star$, the minimum such cost is $(N+d^\star)/2$, which equals $\operatorname{OPT}$ by Lemma~\ref{lem:representation-optimum}. \qed
\end{proof}

\subsection{Randomized evaluation}

We do not construct the multivariate polynomial $Q$ explicitly. Assume $q>N$. Let $\alpha$ assign each indicator variable $Y_e$ and $Z_{v,u}$ independently and uniformly at random from $\mathbb F_q$, using the same
assignment in all matrices $A_{i,j}$. Define $Q_\alpha(t):=Q(t)\big|_{(Y,Z)=\alpha}$. All probabilities below are taken over the random choice of $\alpha$.

After substituting the values assigned by $\alpha$ for the indicator variables, every $D_{i,j}(t)$ and $Q_{i,j}(t)$ becomes a
univariate polynomial in $t$ of degree at most $N$. We evaluate these
polynomials at $N+1$ distinct field elements. For each value of $t$, we
compute all determinants $D_{i,j}(t)$ and then all values $Q_{i,j}(t)$ using
Lemma~\ref{lem:first-empty-prefix-recurrence}. Since $\deg Q_\alpha\leq N$, its values at $N+1$ distinct field elements uniquely determine $Q_\alpha(t)$, which we recover by univariate interpolation.
Write
\[
Q(t)=\sum_{d=0}^N C_d(Y,Z)t^d,
\qquad
Q_\alpha(t)=\sum_{d=0}^N C_d(\alpha)t^d.
\]
Every monomial contributing to $C_d$ has total degree in these variables at most $2N$. Indeed, a representation with matching $M$ has
$d=N-2|M|$ unmatched vertices and contributes degree $2|M|+2d=2N-2|M|\leq 2N$.
Therefore, whenever $C_d$ is not identically zero, the Schwartz--Zippel lemma~\cite{Schwartz1980,Zippel1979} gives $\Pr[C_d(\alpha)=0]\leq2N/q$.
In contrast, an identically zero coefficient remains zero under every assignment. The next lemma converts this bound into a one-sided-error estimate of the optimum. 
\begin{lemma}
\label{lem:random-value-oracle}
Suppose the instance is feasible. If $Q_\alpha(t)\not\equiv 0$, let
$\widehat d=\min\{d:[t^d]Q_\alpha(t)\neq 0\}$ and
$\widehat{\operatorname{OPT}}=(N+\widehat d)/2$.
If $Q_\alpha(t)\equiv 0$, set $\widehat{\operatorname{OPT}}=N$.
Then $\widehat{\operatorname{OPT}}\geq\operatorname{OPT}$ always, and
$\Pr[\widehat{\operatorname{OPT}}=\operatorname{OPT}]
\geq 1-2N/q$.
\end{lemma}

\begin{proof}
Let $d^\star$ be as in Corollary~\ref{cor:optimum-from-q}, so that
$\operatorname{OPT}=(N+d^\star)/2$. For every $d<d^\star$, the
coefficient $C_d$ is identically zero, so $C_d(\alpha)=0$. Thus, if
$Q_\alpha(t)\not\equiv 0$, then $\widehat d\ge d^\star$ and hence
$\widehat{\operatorname{OPT}}\ge\operatorname{OPT}$. If
$Q_\alpha(t)\equiv 0$, then $\widehat{\operatorname{OPT}}=N$, which is
also at least $\operatorname{OPT}$ since $d^\star\le N$.

The polynomial $C_{d^\star}$ is nonzero and has total degree at most $2N$. By the Schwartz--Zippel lemma, $\Pr[C_{d^\star}(\alpha)=0]\leq 2N/q$.
If $C_{d^\star}(\alpha)\neq0$, then $\widehat d=d^\star$, and
Corollary~\ref{cor:optimum-from-q} gives
$\widehat{\operatorname{OPT}}=\operatorname{OPT}$. Therefore, $\Pr[\widehat{\operatorname{OPT}}=\operatorname{OPT}] \ge \Pr[C_{d^\star}(\alpha)\neq 0]
\ge 1-2N/q$. \qed
\end{proof}

The same construction gives a \emph{one-sided decision} test. For an integer $K$, there exists a discriminating code of size at most $K$
if and only if $Q(t)$ has a nonzero coefficient of degree at most $2K-N$.
We answer YES exactly when $Q_\alpha(t)$ has such a coefficient. Thus, the procedure never
answers YES on a NO-instance, while a YES-instance is answered correctly with probability at least $1-2N/q$.

\subsection{Recovering an optimum solution}

We finish the proof of Theorem~\ref{thm:unit-interval-randomized}.
First, test the full input family for feasibility.
If it is not a discriminating code, no subfamily can be one, and the instance
is infeasible.
Otherwise, apply Lemma~\ref{lem:random-value-oracle} and set
$K:=\widehat{\operatorname{OPT}}$.

Initialize $H:=G$ and process each edge $e$ of $G$ one at a time. Using a fresh random assignment, apply the one-sided test described after
Lemma~\ref{lem:random-value-oracle} to determine whether $H-e$ contains
a feasible edge set of size at most $K$. If the test returns YES, delete
$e$ from $H$. Otherwise, keep $e$.

By one-sidedness, each deletion preserves a feasible solution of size at most $K$.
In particular, the set of edges remaining at the end always contains a feasible solution and is itself feasible, since feasibility is monotone under
adding edges.

Suppose that $K=\operatorname{OPT}$ and that every decision query whose
correct answer is YES is answered YES.
Let $E'$ be the final set of remaining edges.
Since all deletions preserve the existence of a solution of size at most $K$,
there is a feasible set $F\subseteq E'$ with $|F|\le K$.
If $E'\setminus F$ contained an edge $e$, then when $e$ was processed the
set $F$ was still available and did not use $e$.
The correct answer to the deletion query would therefore have been YES,
contradicting the fact that $e$ remains.
Thus $E'=F$, and consequently $|E'|\le K=\operatorname{OPT}$.
Hence, $E'$ is an optimum feasible edge set.

It remains to bound the total error probability.
Let $m:=|E(G)|$ be the number of edges after preprocessing. Then $m\le 2n-1$.
Indeed, when unit intervals are ordered by their left endpoints, their right endpoints occur in the same order. Hence the distinct incidence pairs $(a(I),b(I))$ are coordinatewise nondecreasing. Consequently, $a(I)+b(I)$ strictly increases and, since $1\le a(I)+b(I)\le 2n-1$, takes at most $2n-1$ values.

Thus the algorithm makes at most $m+1=O(n)$ randomized value or decision
computations.
Let $q=2^k$ be the smallest power of two satisfying
\[
q>
\max\left\{
N+1,\,
\frac{2N(m+1)}{\delta}
\right\},
\]
and work over the characteristic-two field $\mathbb F_q$.

Each randomized computation fails with probability at most $2N/q$. Hence, by the union bound, the probability that any of the at most $m+1$ computations fails is at most $2N(m+1)/q<\delta$. Therefore, with probability at least $1-\delta$, $K=\operatorname{OPT}$ and every relevant YES-query is answered YES; conditioned on this event, the preceding argument shows that $E'$ is optimum.

Finally, each randomized value or decision computation evaluates the polynomial at $N+1$ values of $t$. Each evaluation computes $O(N^2)$ determinants of order at most $N$ and hence takes $O(N^5)$ field operations using Gaussian elimination. Thus, one computation takes $O(N^6)$ field operations. Since the self-reduction performs $O(m)=O(n)$ computations and $N=O(n)$, the total is $O(n^7)$ field operations. Arithmetic in $\mathbb F_q$ can be performed in $\operatorname{poly}(\log q)$ bit time, so the overall bit complexity is polynomial in the input size and $\log(1/\delta)$.
Mapping each surviving endpoint-graph edge back to its representative unit interval gives the desired discriminating code. This completes the proof of Theorem~\ref{thm:unit-interval-randomized}. \qed

% ======================================

\begin{corollary}
The guarantee of Theorem~\ref{thm:unit-interval-randomized} also holds for the continuous version of the problem with unit intervals.
\end{corollary}
\par\noindent\textit{Proof sketch.} 
As a unit interval $[x,x+1]$ slides, the covered set of points changes only when $x=p_i-1$ or
$x=p_i$ for some input point $p_i$. These values and the midpoints
between consecutive distinct values realize every nonempty covered set
and thus preserve the optimum. For rational input, these $O(n)$ candidates
are computable in polynomial time, so Theorem~\ref{thm:unit-interval-randomized} applies. \qed

\section{Minimum Identifying Code on Unit Interval Graphs is in RP}
\label{sec:min-id-code}

Let $H=(V,E)$ be a unit interval graph. If $H$ contains true twins, then it has no
identifying code, and this can be detected in polynomial time. We may therefore
assume that $H$ has no true twins. Compute a closed unit interval model
$v\mapsto[c_v,c_v+1]$ of $H$ in polynomial time~\cite{Gardi07,Roberts69}, and define
$p_v:=c_v/2$,
$P:=\{p_v:v\in V\}$,
$J_u:=\left[p_u-\frac12,p_u+\frac12\right]$.
The points in $P$ are pairwise distinct: if $c_u=c_v$, then
$N_H[u]=N_H[v]$. Moreover,
\[
p_v\in J_u
\quad\Longleftrightarrow\quad
|c_v-c_u|\le 1
\quad\Longleftrightarrow\quad
v\in N_H[u].
\]
Consequently, $C\subseteq V$ is an identifying code of $H$ if and only if
$\{J_u:u\in C\}$ is a discriminating code for $(P,\mathcal S)$, where
$\mathcal S:=\{J_u:u\in V\}$. This correspondence is computable in polynomial
time and preserves solution size.
Conversely, consider an instance in which $\mathcal S=
\left\{
\bigl[p-\tfrac12,p+\tfrac12\bigr]:p\in P
\right\}$.

The intervals $\{[2p,2p+1]:p\in P\}$ form a unit interval model of a graph
whose closed-neighbourhood incidence relation is exactly the point--interval
incidence relation of $(P,\mathcal S)$. Hence
\textsc{Min-ID-Code} on unit interval graphs is equivalent to
\textsc{Discrete-G-Min-Disc-Code} restricted to these centred instances.

\begin{corollary}
\label{cor:min-id-unit-interval-rp}
For every $\delta>0$, there is a randomized polynomial-time algorithm for
\textsc{Min-ID-Code} on unit interval graphs. It correctly reports graphs
having no identifying code; otherwise, it always returns an identifying code
and returns a minimum one with probability at least $1-\delta$.
Consequently, the decision version belongs to $\mathrm{RP}$.
\end{corollary}

\begin{proof}
Construct the corresponding centred unit-interval instance and apply
Theorem~\ref{thm:unit-interval-randomized}. The size-preserving correspondence
above transfers both feasibility and optimality back to the input graph. \qed
\end{proof}

\section{Arbitrary Intervals and Cycle Augmentation}
\label{sec:interval-cycap}
We now consider \DGMDC{} for a point set $P\subset\mathbb R$ and a finite
family $\mathcal S$ of closed intervals of arbitrary, possibly different,
lengths and nonnegative weights $w(s)$. The unweighted problem is
obtained by setting $w(s)=1$ for every $s\in\mathcal S$.
In \emph{Cycle Augmentation} (\CycAP), the input is a cycle $C$ and a set $L\subseteq\binom{V(C)}2$ of links with nonnegative weights. The goal is to select a minimum-weight set $A\subseteq L$ such that the multigraph $C+A$ is $3$-edge-connected. A selected link parallel to a cycle edge counts as a separate edge. We assume $n\ge2$, since instances with at most one point are immediate.

Use the point order $p_1<\cdots<p_n$ and gaps $g_0,\ldots,g_n$ from the endpoint-graph construction. Discard intervals containing no point of $P$. Among intervals containing exactly the same points of $P$, retain one of minimum weight. Form the \emph{gap cycle} $C_P$ by joining consecutive gaps with edges $e_i=g_{i-1}g_i$ for $i\in[n]$ and adding the closing edge $e_0=g_ng_0$. Each $e_i$ with $i\in[n]$ represents $p_i$. An interval $s$ containing precisely $p_a,\ldots,p_b$ becomes the link $\ell_s=g_{a-1}g_b$ of weight $w(s)$.
Let $L_{\mathcal S}$ and $A_{\mathcal D}$ denote the links corresponding to $\mathcal S$ and $\mathcal D\subseteq\mathcal S$, respectively.

\begin{theorem}
\label{thm:interval-cycap}
The following statements hold.
\begin{enumerate}
\renewcommand{\labelenumi}{(\roman{enumi})}
\item For every $\mathcal D\subseteq\mathcal S$,
$\mathcal D$ is a discriminating code for $P$
if and only if $C_P+A_{\mathcal D}$ is $3$-edge-connected.
Moreover, the correspondence preserves cost:
$w(A_{\mathcal D})=w(\mathcal D)$; in particular,
$|A_{\mathcal D}|=|\mathcal D|$ in the unweighted case.

\item Conversely, from every weighted \textsc{CycAP} instance $(C,L)$, one
can construct in polynomial time an interval instance $(P,\mathcal S)$ such
that $(C_P,L_{\mathcal S})$ is isomorphic to $(C,L)$ under a
weight-preserving bijection.
\end{enumerate}
\end{theorem}
\begin{proof}
(i) Since deleting one edge of $C_P$ leaves a spanning path, any edge cut of
size at most two in $C_P+A_{\mathcal D}$ must consist of two cycle edges.
Hence, $C_P+A_{\mathcal D}$ is $3$-edge-connected if and only if, for every
$0\le i<j\le n$, some link in $A_{\mathcal D}$ joins the two components of
$C_P-\{e_i,e_j\}$.

Let $s$ contain precisely $p_a,\ldots,p_b$. Between the endpoints of
$\ell_s=g_{a-1}g_b$, consider the cycle path $g_{a-1}g_a\cdots g_b$, whose edges are $e_a,\ldots,e_b$. Thus, $\ell_s$ joins the two components of $C_P-\{e_i,e_j\}$ if and only if this path contains exactly one of $e_i$ and
$e_j$. Introduce a formal point $p_0$ contained in no interval. The preceding
condition is then equivalent to $|s\cap\{p_i,p_j\}|=1$.
For $j\in[n]$, crossing $\{e_0,e_j\}$ is equivalent to covering $p_j$.
For $1\le i<j\le n$, crossing $\{e_i,e_j\}$ is equivalent to discriminating
$p_i$ and $p_j$. Consequently, $A_{\mathcal D}$ crosses every pair of cycle
edges if and only if $\mathcal D$ is a discriminating code.

By preprocessing, distinct retained intervals contain different subsets of $P$ and therefore correspond to distinct links. Since $\ell_s$ is assigned weight $w(s)$, the correspondence preserves both cardinality and total
weight.

(ii) Let the given \textsc{CycAP} instance have cycle
$C=(v_0,\ldots,v_{N-1})$. Set $P=\{p_i=2i:i\in[N-1]\}$.
The resulting gaps are $g_0,\ldots,g_{N-1}$. For every link $\ell=v_av_b$ with $0\le a<b\le N-1$, introduce the interval $s_\ell=[2a+1,\,2b+1]$ and assign it weight $w(s_\ell):=w(\ell)$. This interval contains precisely $p_{a+1},\ldots,p_b$ and therefore corresponds to the link $g_ag_b$.
The bijection $v_i\mapsto g_i$ maps $C$ to $C_P$ and every link $\ell$ to
the corresponding link of $L_{\mathcal S}$, preserving its weight. The
construction is clearly polynomial-time. \qed
\end{proof}

\begin{corollary}\label{cor:interval-approx}
For arbitrary intervals, the unweighted
\textup{\textsc{Discrete-G-Min-Disc-Code}} problem is APX-hard and admits a
polynomial-time $1.29$-approximation. For some fixed $\varepsilon_0>0$, it is NP-hard to approximate within $1+\varepsilon_0$. With nonnegative weights, it admits a
polynomial-time $(1.5+\varepsilon)$-approximation for every
$\varepsilon>0$. 
\end{corollary}

\begin{proof}
By Theorem~\ref{thm:interval-cycap}, these results transfer from
\textsc{CycAP}. The fixed hardness gap follows from
\cite[Theorem~6]{GalvezGJS21}. Moreover, every
\textsc{CycAP} instance is a leaf-to-leaf Cactus Augmentation instance, so
the $1.29$-approximation of
\cite[Theorem~1]{CecchettoTraubZenklusen2024} applies. The weighted
$(1.5+\varepsilon)$-approximation follows from \cite{TraubZ23}. \qed
\end{proof}

\section{Axis-Parallel Unit Squares}
\label{sec:unit-squares}

Here $\mathcal S$ is a finite family of closed axis-parallel unit squares,
and $(P,\mathcal S)$ is feasible, i.e., $\mathcal S$ itself is a feasible solution or code. Dey et al.~\cite{DeyFoucaudNandySen2023}
proved NP-completeness and gave a polynomial-time algorithm returning a code of
size at most $64\,\mathrm{OPT}+1$. We strengthen both bounds. Proofs appear in \iffullversion Appendix~\ref{app:squares}\else the full version\fi.

\begin{theorem}\label{thm:squares-hardness}
With axis-parallel unit squares, \textup{\textsc{Discrete-G-Min-Disc-Code}} is APX-hard: for
the constant $\varepsilon_0$ of Corollary~\ref{cor:interval-approx}, it is
NP-hard to approximate within $1+\varepsilon_0$, even if all points of $P$ lie
on the line $y=x$.
\end{theorem}

In \emph{line-stabbed rectangle hitting}, we seek a smallest subset of a finite point set $Q$ meeting every input rectangle. The rectangles are closed, axis-parallel, of unit height, and intersect a common horizontal line. An LP-relative bound is measured against the fractional hitting optimum.

For the unit-square instance, let $\mathcal S(p,q)$ consist of the squares containing exactly one of $p,q$. Let $\mathrm{LP}_0$ minimize $\sum_{S\in\mathcal S}x_S$ subject to $x_S\ge0$ and $\sum_{S\in\mathcal S(p,q)}x_S\ge1$ for each distinct $p,q\in P$. Thus $\mathrm{LP}_0\le\mathrm{OPT}$. Once every pair is separated, at most one point is uncovered. Adding a square covering it accounts for the term $+1$ below.

\begin{lemma}[Dey et al.~\cite{DeyFoucaudNandySen2023}]\label{lem:dey-framework}
If line-stabbed rectangle hitting has an LP-relative $\alpha$-approximation
running in polynomial time, then for unit squares a code of size at most
$16\alpha\,\mathrm{LP}_0+1\le16\alpha\,\mathrm{OPT}+1$ can be computed in
polynomial time.
\end{lemma}

\begin{theorem}\label{thm:line-stabbed-3}
Line-stabbed rectangle hitting has an LP-relative $3$-approximation running
in polynomial time.
\end{theorem}

\iffullversion
The proof is in Appendix~\ref{app:squares}. Subsection~\ref{app:visibility-graph} constructs the \emph{visibility graph} and proves its outerplanarity.
Subsection~\ref{app:line-stabbed-proof} applies the rounding lemma from
Subsection~\ref{app:bounded-treewidth-rounding} to obtain the factor of three.
\else
The proof appears in the appendix of the full version, in the subsection
devoted to Theorem~\ref{thm:line-stabbed-3} and Corollary~\ref{cor:squares-48}.
\fi
Fig.~\ref{fig:anchored-visibility} illustrates the anchored segments
and the visibility graph used in the proof.

\begin{figure}[tb]
\centering
\begin{tikzpicture}[x=0.83cm,y=1.05cm,font=\small,
  anchorbar/.style={line width=1pt},sight/.style={densely dashed,thick}]
\draw[gray] (0,0) rectangle (4.5,1.55);
\draw[anchorbar] (.55,0)--(.55,1.34);
\draw[anchorbar] (1.7,1.55)--(1.7,1.02);
\draw[anchorbar] (2.85,0)--(2.85,.43);
\draw[anchorbar] (4,1.55)--(4,.32);
\draw[sight] (.35,.71)--(4.2,.71);
\draw[sight] (.35,1.18)--(4.2,1.18);
\foreach \x/\lab in {.55/a,2.85/c} \node[below] at (\x,0) {$\lab$};
\foreach \x/\lab in {1.7/b,4/d} \node[above] at (\x,1.55) {$\lab$};
\begin{scope}[xshift=5.2cm]
\draw[gray] (0,0) rectangle (4.5,1.55);
\coordinate (a) at (.55,0); \coordinate (b) at (1.7,1.55);
\coordinate (c) at (2.85,0); \coordinate (d) at (4,1.55);
\draw[thick] (a)--(.66,.71)--(3.89,.71)--(d);
\draw[thick] (a)--(.66,1.22)--(1.59,1.22)--(b);
\draw[thick] (b)--(1.81,1.14)--(3.89,1.14)--(d);
\foreach \v in {a,b,c,d} \fill (\v) circle (1.65pt);
\foreach \v in {a,c} \node[below] at (\v) {$\v$};
\foreach \v in {b,d} \node[above] at (\v) {$\v$};
\end{scope}
\end{tikzpicture}
\caption{Left: each solid vertical segment represents a candidate point,
and each dashed horizontal segment represents an input rectangle.
Two segments intersect exactly when the rectangle contains the point.
Right: joining consecutive candidates along each dashed segment gives
the visibility graph. The lower segment gives the edge $ad$, and the
upper segment gives $ab$ and $bd$. All four vertices lie on the boundary.}
\label{fig:anchored-visibility}
\end{figure}
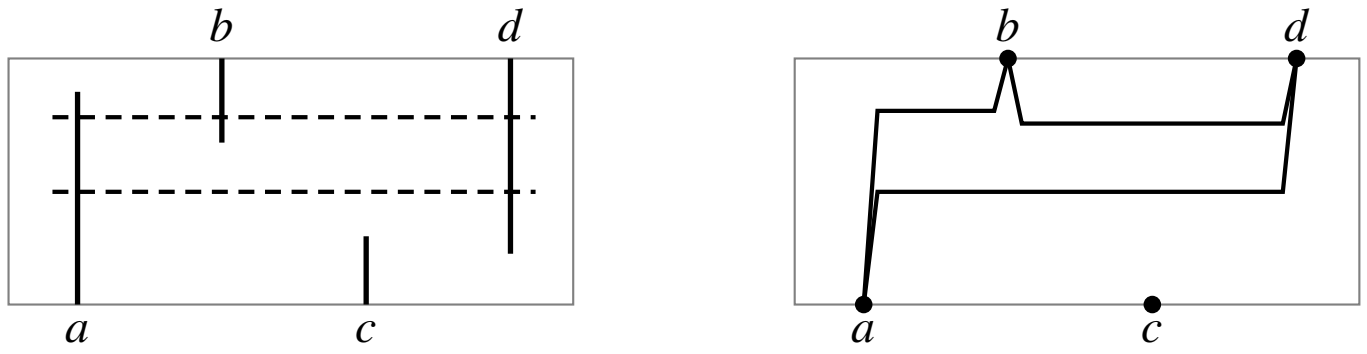
\begin{corollary}\label{cor:squares-48}
There is a polynomial-time algorithm for the unit-square problem returning a discriminating
code of size at most $48\,\mathrm{LP}_0+1\le48\,\mathrm{OPT}+1$.
\end{corollary}

\bibliographystyle{splncs04}
\bibliography{references}

\iffullversion\appendix

\section{Omitted Proofs of Section~\ref{sec:unit-squares}}
\label{app:squares}

Throughout, squares and rectangles are closed and axis-parallel. For a point
$p$, let $U_p=[p_x-\frac12,p_x+\frac12]\times[p_y-\frac12,p_y+\frac12]$.
The unit square centred at $c$ contains $p$ if and only if $c\in U_p$,
since both conditions are equivalent to $\|c-p\|_\infty\le \tfrac12$.
For $\mathcal D\subseteq\mathcal S$ and $p\in P$, the code of $p$
is $\{S\in\mathcal D:p\in S\}$. 
For a vector $x\ge0$ and a finite set $A$ we write $x(A)=\sum_{a\in A}x_a$.

\subsection{Proof of Theorem~\ref{thm:squares-hardness}}
\begin{proof}
We give an L-reduction from \DGMDC{} with arbitrary intervals, with
constants $\alpha=\beta=1$. 
Let $\varepsilon_0>0$ be as in Corollary~\ref{cor:interval-approx}. The proof of that corollary shows that it is NP-hard to approximate the unweighted
interval problem within $1+\varepsilon_0$ already on the instances produced by Theorem~\ref{thm:interval-cycap}\,(ii), in which every interval is closed.
Let $X=(P,\mathcal S)$ be such an instance. 
By translating and uniformly
scaling the instance, we may assume that all input points and interval
endpoints lie in $[0,1/2]$. The transformation takes polynomial time and preserves all
point--interval incidences. We keep the original notation and interval labels.

Map each point $p\in P$ to $p'=(p,p)$ on the line
$\ell=\{(t,t):t\in\mathbb R\}$.
For each interval $I=[a,b]\in\mathcal S$, define the unit square
\begin{equation}
\label{eq:interval-to-unit-square}
S(I)=[a,a+1]\times[b-1,b].
\end{equation}
Since $0\le b-a\le 1/2$, the intersection with $\ell$ is exactly
\begin{equation}
\label{eq:square-diagonal-trace}
\begin{aligned}
S(I)\cap\ell
  &= \{(t,t): t\in[a,a+1]\cap[b-1,b]\}\\
  &= \{(t,t): t\in[a,b]\}.
\end{aligned}
\end{equation}
Thus $p\in I$ if and only if $p'\in S(I)$; see
Figure~\ref{fig:interval-to-unit-square}.

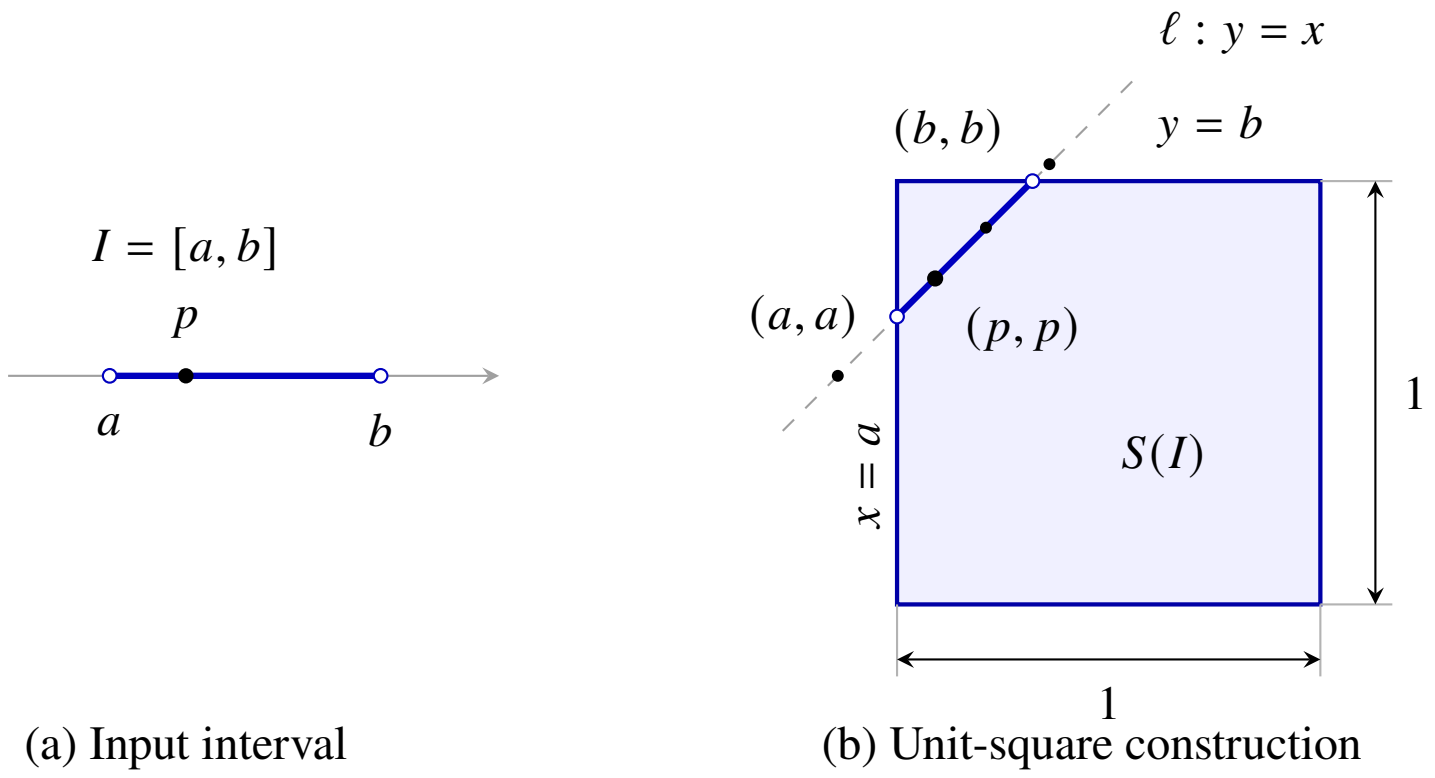
\begin{figure}[htbp]
\centering
\begin{tikzpicture}[scale=0.8,x=3.5cm,y=3.5cm,>=stealth,
                    every node/.style={font=\small}]
  % Illustrative normalized endpoints: a=0.14, b=0.46.
  \def\ia{0.14}
  \def\ib{0.46}
  \def\ip{0.23}

  % Left panel: an input point contained in an interval.
  \begin{scope}[x=7cm]
    \draw[gray!75,->] (0.02,0) -- (0.60,0);
    \draw[very thick,blue!75!black] (\ia,0) -- (\ib,0);
    \draw[blue!75!black,fill=white]
      (\ia,0) circle[radius=1.6pt];
    \draw[blue!75!black,fill=white]
      (\ib,0) circle[radius=1.6pt];
    \fill (\ip,0) circle[radius=1.8pt];
    \node[below=4pt] at (\ia,0) {$a$};
    \node[below=4pt] at (\ib,0) {$b$};
    \node[above=4pt] at (\ip,0) {$p$};
    \node at (\ip,0.30) {$I=[a,b]$};
    \node at (\ip,-0.88) {(a) Input interval};
  \end{scope}

  % Right panel: the corresponding point and unit square.
  \begin{scope}[shift={(2,0)}]
  \fill[blue!6] (\ia,{\ib-1}) rectangle ({\ia+1},\ib);
  \draw[thick,blue!65!black]
    (\ia,{\ib-1}) rectangle ({\ia+1},\ib);
  \node at (0.77,-0.19) {$S(I)$};

  % The diagonal, and its exact intersection with the square.
  \draw[gray!75,dashed] (-0.13,-0.13) -- (0.72,0.72)
    node[above right,text=black] {$\ell:y=x$};
  \draw[very thick,blue!75!black] (\ia,\ia) -- (\ib,\ib);
  \foreach \t in {0.0,0.35,0.50}
    \fill (\t,\t) circle[radius=1.4pt];
  \fill (\ip,\ip) circle[radius=1.9pt];
  \node[below right=3pt] at (\ip,\ip) {$(p,p)$};
  \draw[blue!75!black,fill=white]
    (\ia,\ia) circle[radius=1.6pt];
  \draw[blue!75!black,fill=white]
    (\ib,\ib) circle[radius=1.6pt];
  \node[left=4pt] at (\ia,\ia) {$(a,a)$};
  \node[above left=3pt] at (\ib,\ib) {$(b,b)$};
  \node[above=3pt] at (0.88,\ib) {$y=b$};
  \node[rotate=90,above=3pt] at (\ia,-0.27) {$x=a$};

  % Unit side lengths, with dimension guides outside the square.
  \draw[gray!60] (\ia,{\ib-1}) -- (\ia,{\ib-1.17});
  \draw[gray!60] ({\ia+1},{\ib-1}) -- ({\ia+1},{\ib-1.17});
  \draw[<->] (\ia,{\ib-1.13}) --
    node[below=2pt] {$1$} ({\ia+1},{\ib-1.13});
  \draw[gray!60] ({\ia+1},{\ib-1}) -- ({\ia+1.17},{\ib-1});
  \draw[gray!60] ({\ia+1},\ib) -- ({\ia+1.17},\ib);
  \draw[<->] ({\ia+1.13},{\ib-1}) --
    node[right=2pt] {$1$} ({\ia+1.13},\ib);
  \node at (0.60,-0.88) {(b) Unit-square construction};
  \end{scope}
\end{tikzpicture}
\caption{(a) an input interval $I=[a,b]$ containing a point $p$.
(b) the unit square $S(I)$ intersects $\ell$ exactly in the highlighted segment from $(a,a)$ to $(b,b)$, and contains the corresponding point $(p,p)$.}
\label{fig:interval-to-unit-square}
\end{figure}

Set $P'=\{(p,p):p\in P\}$ and
$\mathcal T=\{S(I):I\in\mathcal S\}$, and define
$f(X)=(P',\mathcal T)$. The map $I\mapsto S(I)$ is injective, since the
left and top sides of $S(I)$ determine $a$ and $b$, respectively.
Hence every subfamily $\mathcal D\subseteq\mathcal S$ corresponds to a
subfamily $\mathcal T_{\mathcal D}=\{S(I):I\in\mathcal D\}$ of the same
cardinality. By the incidence equivalence, a point has a nonempty code
in one instance exactly when its image does in the other, and two
points have distinct codes exactly when their images do. Therefore
$\mathcal D$ is feasible if and only if $\mathcal T_{\mathcal D}$ is
feasible, and $\OPT(f(X))=\OPT(X)$.

For a feasible solution $\mathcal T'\subseteq\mathcal T$, define
$g(X,\mathcal T')=\{I\in\mathcal S:S(I)\in\mathcal T'\}$.
This is feasible for $X$, and
\begin{equation*}
|g(X,\mathcal T')|-\OPT(X)
=|\mathcal T'|-\OPT(f(X)).
\end{equation*}
Both maps are polynomial-time, so they form an L-reduction with
$\alpha=\beta=1$. The APX-hardness for arbitrary intervals now implies the theorem. \qed
\end{proof}

\subsection{Proof of Lemma~\ref{lem:dey-framework}}
We follow the framework of Dey et al.~\cite[Section~3.3]{DeyFoucaudNandySen2023}
and show that a polynomial-time LP-relative $\alpha$-approximation for
\emph{line-stabbed rectangle hitting} yields a solution of size at most
$16\alpha\,\mathrm{LP}_0+1$.
For distinct $p,q\in P$, let $\mathcal S(p,q)$ consist of the squares
in $\mathcal S$ that contain exactly one of $p$ and~$q$.
Let $\mathrm{LP}_0$ be the minimum of $x(\mathcal S)$ over all $x\ge0$
satisfying $x(\mathcal S(p,q))\ge1$ for every pair of distinct points
$p,q\in P$. Since the indicator vector of every feasible discriminating
code satisfies these constraints, $\mathrm{LP}_0\le\mathrm{OPT}$.

In \emph{line-stabbed rectangle hitting} we are given a finite set $Q$ of
points and a finite family $\mathcal R$ of closed rectangles
$[a,b]\times[t,t+1]$ with $t\in[-1,0]$, all intersecting the line
$\lambda=\mathbb R\times\{0\}$, such that each $R\in\mathcal R$ contains a
point of $Q$. An algorithm is an \emph{LP-relative $\alpha$-approximation} if
it returns $X\subseteq Q$ hitting every $R\in\mathcal R$ with
$|X|\le\alpha\,\mathrm{LP}$, where $\mathrm{LP}$ is the minimum of $x(Q)$
over $x\ge0$ with $x(Q\cap R)\ge1$ for all $R\in\mathcal R$.

Squares with the same centre contain exactly the same input points,
so we may retain one representative and let $Q$ be the set of
remaining centres. We index the LP variables by these centres.
The square centred at $c\in Q$ discriminates $p,p'$ if and only if
$c\in(U_p\setminus U_{p'})\cup(U_{p'}\setminus U_p)$. Let $x$ be an optimal
solution of the LP defining $\mathrm{LP}_0$. It exists and can be computed in
polynomial time, since $\mathcal S$ is a discriminating code and the LP has
$O(|P|^2)$ constraints.

\emph{Step 1 (choosing a side).}
For each unordered pair $\{p,q\}$, the LP constraint gives
\[
x\bigl(Q\cap(U_p\setminus U_q)\bigr)
+x\bigl(Q\cap(U_q\setminus U_p)\bigr)\ge 1.
\]
Interchanging $p$ and $q$ if necessary, assume that
$x\bigl(Q\cap(U_p\setminus U_q)\bigr)\ge\tfrac12$.

\emph{Step 2 (parts).} For each ordered pair $(p,q)$ chosen in Step~1, define
\[
A_{pq}=\{c\in U_p:|c_x-q_x|>\tfrac12\},\qquad
B_{pq}=\{c\in U_p:|c_y-q_y|>\tfrac12\}.
\]
Then $U_p\setminus U_q=A_{pq}\cup B_{pq}$. The set
$[p_x-\frac12,p_x+\frac12]\setminus[q_x-\frac12,q_x+\frac12]$ is a single,
possibly empty or half-open, interval because both intervals have length $1$.
Hence $A_{pq}=I\times[p_y-\frac12,p_y+\frac12]$ for an interval $I$, and
symmetrically $B_{pq}=[p_x-\frac12,p_x+\frac12]\times I'$. Since
$A_{pq}\cup B_{pq}=U_p\setminus U_q$ and $x\ge0$,
\[
x(Q\cap A_{pq})+x(Q\cap B_{pq})
\ge x(Q\cap(U_p\setminus U_q))\ge\tfrac12.
\]
Choose a part $K_{pq}\in\{A_{pq},B_{pq}\}$ with
$x(Q\cap K_{pq})\ge\tfrac14$. Thus $y=4x$
satisfies $y(Q\cap K_{pq})\ge1$ for all pairs.

\emph{Step 3 (closing).} If $K_{pq}=A_{pq}$, let $a$ and $b$ be the minimum
and maximum $x$-coordinate of the (nonempty) set $Q\cap A_{pq}$, and let
$R_{pq}=[a,b]\times[t,t+1]$ with $t=p_y-\frac12$. As $[a,b]\subseteq I$, we
have $Q\cap R_{pq}=Q\cap A_{pq}$. The case $K_{pq}=B_{pq}$ is symmetric and
yields a closed rectangle of unit width. Let $\mathcal R_A$ and $\mathcal R_B$
be the resulting families of unit-height and unit-width rectangles.

\emph{Step 4 (lines).} For $R=[a,b]\times[t,t+1]\in\mathcal R_A$ let
$k(R)=\lceil t\rceil$. Write $k=k(R)$. Since $k-1<t\le k\le t+1\le k+1$, the rectangle intersects
$y=k$ and lies in the half-open slab $\Sigma_k=\mathbb R\times(k-1,k+1]$.
For each $k$ assigned to at least one rectangle,
translating by $(0,-k)$ turns $(Q,\{R\in\mathcal R_A:k(R)=k\})$ into a
line-stabbed instance $\mathcal I_k$, since $t-k\in(-1,0]$; each of its
rectangles contains a point of $Q$. Its LP optimum satisfies
$\mathrm{LP}(\mathcal I_k)\le y(Q\cap\Sigma_k)$, because the restriction of $y$ to $Q\cap\Sigma_k$ is feasible. If $k\ne k'$ have equal parity, then
$\Sigma_k\cap\Sigma_{k'}=\varnothing$. Hence
\[
\sum_k\mathrm{LP}(\mathcal I_k)
\le\sum_{k\ \mathrm{even}}y(Q\cap\Sigma_k)+\sum_{k\ \mathrm{odd}}y(Q\cap\Sigma_k)
\le2\,y(Q)=8\,\mathrm{LP}_0 .
\]
The same holds for $\mathcal R_B$ after exchanging the coordinates.

\emph{Step 5 (rounding).} Apply the LP-relative $\alpha$-approximation to every
$\mathcal I_k$ in both orientations. Map the selected centres back to their
original coordinates and let $\mathcal D$ consist of the corresponding
squares. Then
$|\mathcal D|\le\alpha(8+8)\,\mathrm{LP}_0=16\alpha\,\mathrm{LP}_0$. For every
pair, the rectangle $R_{pq}$ contains a selected centre $c$. Then
$c\in K_{pq}\subseteq U_p\setminus U_q$, so the square centred at $c$ contains
$p$ and not $q$. Thus $\mathcal D$ discriminates every pair.

\emph{Step 6 (coverage).} At most one point has an empty code, since $\mathcal D$
discriminates every pair. If such a point exists, add any input square
containing it. All previously distinguished pairs remain distinguished,
so the resulting family is a code of size at most
$16\alpha\,\mathrm{LP}_0+1\le16\alpha\,\mathrm{OPT}+1$.
Every step runs in polynomial time. \qed

\subsection{Anchored segments and the visibility graph}
\label{app:visibility-graph}

Fix a line-stabbed instance $(Q,\mathcal R)$ and an indexing of $Q$.
For $q=(x_q,y_q)\in Q$, discard $q$ if $|y_q|>1$: every rectangle
$R=[a,b]\times[t,t+1]$ has $t\in[-1,0]$ and hence lies in
$\mathbb R\times[-1,1]$. For each remaining point $q$, define
\[
J_q=[y_q-1,y_q]\cap[-1,0]
=\begin{cases}
[-1,y_q] & \text{if } y_q\le0,\\
[y_q-1,0] & \text{if } y_q>0.
\end{cases}
\]
Represent $q$ by the vertical segment $\{x_q\}\times J_q$ in the strip
$\mathbb R\times[-1,0]$. We call $q$ \emph{down} if $y_q\le0$ and
\emph{up} otherwise: its segment is anchored at the bottom of the strip in the first case and at the top in the second. In the left panel of Fig.~\ref{fig:anchored-visibility}, the down points $a$ and $c$ are represented by bottom-anchored segments, and the up points $b$ and $d$ by top-anchored segments. 

\begin{lemma}\label{lem:app-anchored}
For all $q$ and $R=[a,b]\times[t,t+1]\in\mathcal R$: $q\in R$ iff
$x_q\in[a,b]$ and $t\in J_q$.
\end{lemma}

\begin{proof}
A point $q$ lies in $R$ exactly when $x_q\in[a,b]$ and
$t\le y_q\le t+1$. Since $t\in[-1,0]$, the latter condition is
equivalent to $t\in[y_q-1,y_q]\cap[-1,0]=J_q$. \qed
\end{proof}

Thus $q\in R$ exactly when the vertical segment $\{x_q\}\times J_q$
intersects the horizontal segment $[a,b]\times\{t\}$ representing $R$.
Order the points of $Q$ by increasing $x$-coordinate, breaking ties by
increasing index. Denote this order by $\prec$. For
$R\in\mathcal R$ let $q_1\prec\dots\prec q_r$ be the points of $Q\cap R$
($r\ge1$ by assumption), and let $P_R$ be the path $q_1q_2\cdots q_r$. The
\emph{visibility graph} is the simple graph $G$ with $V(G)=Q$ and
$E(G)=\bigcup_R E(P_R)$. Thus for each rectangle $R$, the path $P_R$ in $G$ has vertex set
$Q\cap R$. The right panel of Fig.~\ref{fig:anchored-visibility} shows the visibility
graph for the example in the left panel. To prove outerplanarity of $G$, we first redraw the segments in general position while preserving the visibility graph.

\begin{lemma}[General position]\label{lem:app-general-position}
The segments can be redrawn with integer coordinates in the strip
$\mathbb{R}\times[0,N]$ for some positive integer $N$.
Each point $q\in Q$ is represented by a vertical segment
$\{\xi_q\}\times[\ell_q,h_q]$, where $0\le\ell_q<h_q\le N$.
Each rectangle $R\in\mathcal R$ is represented by a horizontal segment
$[a'_R,b'_R]\times\{\tau_R\}$, where $a'_R\le b'_R$.
The redrawing has the following properties.
\begin{enumerate}
\item In $\prec$-order, the points of $Q$ receive the $x$-coordinates
      $2,4,\dots,2|Q|$.
\item If $q$ is down, its segment is anchored at the bottom ($\ell_q=0$).
      If $q$ is up, its segment is anchored at the top ($h_q=N$).
\item Each horizontal segment lies at a height $1\le\tau_R\le N-1$
      different from every vertical endpoint height.
\item The horizontal segment for $R$ meets the vertical segment for $q$
      if and only if $q\in R$. Equivalently, $q\in R$ if and only if
      $a'_R\le\xi_q\le b'_R$ and $\ell_q\le\tau_R\le h_q$.
\end{enumerate}
By (1) and (4), the redrawing preserves each path $P_R$ and hence
the visibility graph $G$.
\end{lemma}
\begin{proof}
Let $\rho_q\in\{1,\dots,|Q|\}$ be the rank of $q$ under $\prec$, and let
$\xi_q=2\rho_q$. For $R=[a,b]\times[t,t+1]$, the points with $x_q\in[a,b]$
form a contiguous block in $\prec$-order, because $\prec$ sorts by
$x$-coordinate first. The block is nonempty because $R$ contains a point of
$Q$. If the block runs from rank $i$ to rank $j$, set $a'_R=2i-1$ and $b'_R=2j+1$. Then $a'_R\le\xi_q\le b'_R$ exactly when $i\le\rho_q\le j$, that is, when $x_q\in[a,b]$.

When several heights coincide, we order the lower endpoints of up segments first, the rectangle heights next, and the upper endpoints
of down segments last. Thus a horizontal segment that originally met
a vertical segment at its endpoint now meets its interior. To implement this
tie-breaking rule, consider the set $K$ of pairs consisting of $(y_q,2)$ for each
down $q$, $(y_q-1,0)$ for each up $q$, and $(t,1)$ for each rectangle with
bottom $t$. Order the pairs in $K$ lexicographically, and let $\operatorname{rank}(p)$
denote the position of $p$ in this order, starting at~$1$. Set $N=|K|+1$. For
down $q$ let $\ell_q=0$ and $h_q=\mathrm{rank}(y_q,2)$; for up $q$ let
$\ell_q=\mathrm{rank}(y_q-1,0)$ and $h_q=N$; let
$\tau_R=\mathrm{rank}(t,1)$. Then (2) and (3) hold because the second
components differ. For a down $q$, $t\in J_q$ iff $t\le y_q$ iff
$(t,1)<(y_q,2)$ iff $\tau_R\le h_q$, since equal first components are ordered
by the second. For an up $q$, $t\in J_q$ iff $y_q-1\le t$ iff
$(y_q-1,0)<(t,1)$ iff $\ell_q\le\tau_R$. Together with Lemma~\ref{lem:app-anchored},
this proves (4). \qed
\end{proof}

\begin{lemma}\label{lem:app-outerplanar}
The visibility graph $G$ is outerplanar.
\end{lemma}

\begin{proof}
Start with the segment drawing given by Lemma~\ref{lem:app-general-position}.
Call $q$ \emph{active} at height $s$ if its vertical segment meets the
line $y=s$, that is, if $\ell_q\le s\le h_q$. For each edge $qq'$, we
will draw its horizontal part at a height where $q$ and $q'$ are
consecutive in the left-to-right order of active points.

Let $B=[0,2|Q|+2]\times[0,N]$. To make room to connect the horizontal part of each edge to its two vertices, set $\delta=\frac14$ and thicken each
vertical segment to the rectangle
\[
T_q=[\xi_q-\delta,\xi_q+\delta]\times[\ell_q,h_q].
\]
These rectangles lie in $B$ and are pairwise disjoint, since their
centres have $x$-coordinates $2,4,\dots,2|Q|$. Each has nonempty
interior because $\ell_q<h_q$. Represent vertex $q$ by the midpoint
$v_q$ of the bottom side of $T_q$ if $q$ is down, and of its top side
if $q$ is up. In either case, $v_q$ lies on $\partial B$.

Let $e=qq'\in E(G)$ with $\xi_q<\xi_{q'}$. Choose a rectangle $R$ for which $q$ and $q'$ are consecutive on $P_R$.
Both are active at $\tau_R$ by (4). Any point $q''$ strictly between $q$ and $q'$ in the order $\prec$
satisfies $a'_R\le \xi_{q''}\le b'_R$. If it were active
at $\tau_R$, it too would belong to $R$ by (4), contradicting consecutiveness.

Several edges may use the same rectangle height, so we shift their horizontal
parts to distinct nearby heights. All $\ell_{q''},h_{q''}$ are integers
different from the integer $\tau_R$ by (3). Hence on
$I_e=(\tau_R-\frac12,\tau_R+\frac12)$ the set of active points is constant:
$q$ and $q'$ are active with heights strictly inside their ranges, and no
point strictly between them in the order $\prec$ is active. As $G$ is finite, choose
pairwise distinct heights $s_e\in I_e$ for all edges $e$.

Let $M_e$ be the horizontal segment from $(\xi_q+\delta,s_e)$ to
$(\xi_{q'}-\delta,s_e)$. Complete the drawing of $e$ by joining the
left endpoint of $M_e$ to $v_q$ inside $T_q$ and its right endpoint
to $v_{q'}$ inside $T_{q'}$, in each case by a straight segment.
The horizontal segments $M_e$ are pairwise disjoint, as their heights
differ. $M_e$ intersects no $T_{q''}$ with $\xi_q<\xi_{q''}<\xi_{q'}$, because such $q''$ is inactive at $s_e$. By the range of its $x$-coordinates, $M_e$ intersects $T_q$ and $T_{q'}$
only at its endpoints and meets no other rectangle $T_{q''}$. Inside $T_q$, the segments from $v_q$ to its attachment
points lead to distinct points on the vertical sides of $T_q$ at distinct
heights strictly between $\ell_q$ and $h_q$. Segments to opposite sides lie on opposite sides of the line
$x=\xi_q$ apart from $v_q$, and segments to the same side have distinct
slopes. Hence they meet only at $v_q$. Apart from their endpoints, they
lie in the interior of $T_q$. Hence distinct edges meet only at common endpoints, and we have a plane
drawing of $G$. Every edge lies in $B$ and meets $\partial B$ only at its
endpoints. Thus $\mathbb R^2\setminus B$ lies in the outer face, whose
boundary contains every $v_q$. So all vertices lie on the outer face, and $G$
is outerplanar. \qed
\end{proof}

\begin{corollary}\label{cor:app-tw2}
$G$ has treewidth at most two, and a tree decomposition of width at most two
can be computed in linear time.
\end{corollary}

\begin{proof}
Adding a new vertex in the outer face of the drawing of
Lemma~\ref{lem:app-outerplanar} and joining it to all vertices keeps the graph
planar. If $G$ had a $K_4$ minor, this planar graph would have a $K_5$ minor,
which is impossible since minors of planar graphs are planar. Graphs without a $K_4$ minor have treewidth at most
two~\cite[Thm.~17]{Bodlaender1998}. For fixed width, a tree decomposition can
be found in linear time~\cite{Bodlaender1996}. \qed
\end{proof}

\subsection{Rounding on bounded treewidth}
\label{app:bounded-treewidth-rounding}
We next prove a rounding result for hitting connected subgraphs of a graph of treewidth $k$. The rounding factor is $k+1$, so it is at most three for the visibility graph.

\begin{lemma}[Subtree piercing]\label{lem:app-subtree}
Let $T$ be a tree and let $\mathcal F$ be a finite family of subtrees of $T$.
Suppose $y:V(T)\to\mathbb R_{\ge 0}$ satisfies
$\sum_{v\in V(F)} y(v)\ge 1$ for every $F\in\mathcal F$.
Then one can find in polynomial time a set $Z\subseteq V(T)$ that hits
every subtree in $\mathcal F$ and satisfies
$|Z|\le \sum_{v\in V(T)} y(v)$.
\end{lemma}

\begin{proof}
Root $T$ arbitrarily and set $Z=\varnothing$. Each subtree $F$ has a unique vertex $\mathrm{top}(F)$ closest to
the root, and $\mathrm{top}(F)$ is an ancestor of every vertex of $F$.
Repeatedly pick a subtree $F_i$ not yet met by $Z$ whose top has maximum
depth, and add $z_i=\mathrm{top}(F_i)$ to $Z$. Stop when every subtree is hit.

We claim that $F_1,\dots,F_r$ are pairwise disjoint. Suppose $i<j$ and
$u\in V(F_i)\cap V(F_j)$. Since $F_j$ was still unhit when it was selected
at step $j$, it contains none of $z_1,\ldots,z_{j-1}$. In particular,
$z_i\notin V(F_j)$. Moreover, $F_j$ was eligible at step $i$, so the greedy
choice gives $\mathrm{depth}(z_i)\ge\mathrm{depth}(z_j)$. Both $z_i$ and $z_j$ are ancestors of $u$, so $z_j$ is an ancestor
of $z_i$, and $z_i$ lies on the $z_j$--$u$ path. That path lies in the subtree
$F_j$, so $z_i\in V(F_j)$, a contradiction. Therefore
$y(V(T))\ge\sum_{i=1}^r y(V(F_i))\ge r=|Z|$. \qed
\end{proof}

For subtrees of a tree, the minimum number of vertices hitting all the
subtrees equals the maximum number of pairwise vertex-disjoint subtrees.
Lemma~\ref{lem:app-subtree} gives the LP-relative form of this classical equality, which
also follows from the chordality of subtree intersection
graphs~\cite{Gavril1974} and the Helly property.

\begin{lemma}[Connected-subgraph rounding]\label{lem:app-connected-rounding}
Let $(T,\{B_t\}_{t\in V(T)})$ be a width-$k$ tree decomposition of a
graph $H$, let $\mathcal C$ be a finite family of connected subgraphs of $H$, and let
$x:V(H)\to\mathbb R_{\ge0}$ satisfy $x(V(C))\ge1$ for all $C\in\mathcal C$.
Then one can find in polynomial time a set $X\subseteq V(H)$ meeting every
$C\in\mathcal C$ with $|X|\le(k+1)\,x(V(H))$.
\end{lemma}

\begin{proof}
We will select bags whose union hits every $C\in\mathcal C$ by applying
Lemma~\ref{lem:app-subtree} to the decomposition tree $T$.
For each $v\in V(H)$, choose a node $\phi(v)$ whose bag contains $v$.
Give each node $t$ weight $y(t)=\sum_{v:\phi(v)=t}x(v)$. This assigns
each vertex's weight to exactly one bag, so $y(V(T))=x(V(H))$.

For each $C\in\mathcal C$, let
$S_C=\{t\in V(T):B_t\cap V(C)\ne\varnothing\}$.
The nodes whose bags contain a fixed vertex induce a subtree of $T$.
For adjacent vertices of $C$, the corresponding subtrees intersect
because some bag contains both endpoints. Since $C$ is connected, the
union of these subtrees is connected and has vertex set $S_C$. Thus
$T[S_C]$ is a subtree. For every $v\in V(C)$ we have $\phi(v)\in S_C$,
so $y(S_C)\ge x(V(C))\ge1$.

By Lemma~\ref{lem:app-subtree}, we can find a set $Z\subseteq V(T)$
meeting every $T[S_C]$ with $|Z|\le y(V(T))$. Let
$X=\bigcup_{t\in Z}B_t$. For each $C\in\mathcal C$, some
$t\in Z\cap S_C$ has a bag containing a vertex of $C$, so $X$ meets $C$.
Each bag has at most $k+1$ vertices, so
$|X|\le(k+1)|Z|\le(k+1)x(V(H))$. \qed
\end{proof}

\subsection{Proof of Theorem~\ref{thm:line-stabbed-3} and
Corollary~\ref{cor:squares-48}}
\label{app:line-stabbed-proof}

Given a line-stabbed instance $(Q,\mathcal R)$, discard the points with
$|y_q|>1$; they lie in no rectangle, so the LP is unaffected. Compute an
optimal LP solution $x$ of value $\mathrm{LP}$, and build $G$ together with
the paths $P_R$. Then $x(V(P_R))=x(Q\cap R)\ge1$. By
Corollary~\ref{cor:app-tw2}, compute a tree decomposition of $G$ of width at
most two. Lemma~\ref{lem:app-connected-rounding} with $k=2$ and
$\mathcal C=\{P_R\}$ returns $X\subseteq Q$ with $|X|\le3\,\mathrm{LP}$
meeting every $V(P_R)=Q\cap R$, i.e., hitting every rectangle. All steps run
in polynomial time, since $|E(G)|\le\sum_R(|Q\cap R|-1)$. This proves
Theorem~\ref{thm:line-stabbed-3}. Corollary~\ref{cor:squares-48} follows from
Lemma~\ref{lem:dey-framework} with $\alpha=3$. \qed
\fi

\end{document}